\documentclass[11pt]{article}

\usepackage[utf8]{inputenc}
\usepackage[T1]{fontenc}
\usepackage{fullpage}
\usepackage{amsmath,amssymb,amsthm}
\usepackage{mathtools}
\usepackage{enumitem}
\usepackage{algorithm}
\usepackage{algpseudocode}
\usepackage{booktabs}
\usepackage{tikz}
\usetikzlibrary{arrows.meta,positioning,decorations.pathmorphing}
\usepackage[numbers,sort&compress]{natbib}
\usepackage[colorlinks=true,linkcolor=blue!60!black,citecolor=green!40!black,urlcolor=blue!60!black]{hyperref}
\usepackage[capitalise,noabbrev]{cleveref}

\newtheorem{theorem}{Theorem}
\newtheorem{lemma}[theorem]{Lemma}
\newtheorem{proposition}[theorem]{Proposition}

\theoremstyle{definition}
\newtheorem{definition}[theorem]{Definition}
\theoremstyle{remark}
\newtheorem{remark}[theorem]{Remark}

\newcommand{\cR}{\mathcal{R}}
\newcommand{\Par}{P}
\newcommand{\dG}{d_{G}}
\newcommand{\Nb}{N}
\newcommand{\cN}{\mathcal{N}}
\newcommand{\Opt}{R^{*}}
\newcommand{\eps}{\varepsilon}

\title{Tight and Improved Approximations for Parity-Constrained Weighted \texorpdfstring{$k$}{k}-Center and \texorpdfstring{$k$}{k}-Supplier}

\author{Vacharapat Mettanant\thanks{Department of Computer Engineering, Faculty of Engineering at Sriracha, Kasetsart University, Sriracha campus, Chonburi, Thailand. Email: \texttt{vacharapat@eng.src.ku.ac.th}.}}

\begin{document}

\maketitle

\begin{abstract}
In the parity-constrained weighted $k$-center problem, every vertex of a metric space has a nonnegative weight and a parity requirement (odd, even, or none); we must open centers of total weight at most a budget $k$ and assign every vertex to an open center so that each open center receives a number of vertices of the required parity, minimizing the maximum assignment distance. The best known ratio is $7$, due to Li (Discrete Optimization, 2026), improving the $10$-approximation of Xia, Han, and Mei; the unweighted problem, introduced by Kim, Shin, and An, has a $6$-approximation. We give a $3$-approximation for the weighted problem. This is best possible unless $\mathrm{P}=\mathrm{NP}$, even when every vertex is even-constrained, and matches the best possible ratio for weighted $k$-center without parity constraints. We also give a $5$-approximation for the parity-constrained weighted $k$-supplier problem, improving the ratio $9$ known for both the weighted (Li) and the unweighted (Xia, Han, and Mei) versions. Our algorithms keep Li's parity-aware choice of centers and change how parity violations are repaired: representatives are chosen greedily, and parity is fixed by moving single vertices over short distances along a tree that spans the representatives.
\end{abstract}

\section{Introduction}

In the $k$-center problem we are given a metric space $(V,d)$ and an integer $k$, and we must open a set $S\subseteq V$ of at most $k$ centers and assign every vertex to an open center, minimizing the largest distance between a vertex and its center. Gonzalez~\cite{Gon85} and Hochbaum and Shmoys~\cite{HS85} gave $2$-approximations, and Hsu and Nemhauser~\cite{HN79} showed that no $(2-\eps)$-approximation exists unless $\mathrm{P}=\mathrm{NP}$. In the \emph{weighted} (or \emph{knapsack}) $k$-center problem every vertex has an opening weight and the open centers must have total weight at most $k$; in the $k$-supplier problem only facilities may be opened and only clients must be served. Hochbaum and Shmoys~\cite{HS86} gave $3$-approximations for both. For $k$-supplier, the ratio $3$ is best possible unless $\mathrm{P}=\mathrm{NP}$~\cite{HS86}, and Chuzhoy et al.~\cite{CGHKKKN05} proved that the same holds for weighted $k$-center.

Kim, Shin, and An~\cite{KSA20,KSA23} introduced \emph{parity constraints} into facility location and $k$-center. Each vertex is labeled odd, even, or unconstrained, and an open center labeled odd (even) must be assigned an odd (even) number of vertices. Such constraints arise, for example, when clusters must hold an odd number of members to vote, or an even number of members to be paired up~\cite{KSA23}. Parity makes the problem far less local: a clustering of small radius may be infeasible because a single center has a cluster of the wrong parity, and repairing it may require moving vertices across the instance. Kim et al.\ gave a $6$-approximation for parity-constrained $k$-center~\cite{KSA23}. Xia, Han, and Mei studied the $k$-supplier version, with a $9$-approximation~\cite{XHM24supplier,XHM25}, and the weighted $k$-center version, with a $10$-approximation~\cite{XHM24weighted,XHM27}. Very recently, Li~\cite{Li26} improved the weighted $k$-center ratio to $7$ and gave a $9$-approximation for the parity-constrained weighted $k$-supplier problem, which generalizes both of the previous problems; both of Li's results allow unconstrained vertices.

\subsection{Our results}

\begin{table}[t]
\centering
\begin{tabular}{@{}lcccc@{}}
\toprule
Problem & Previous & Reference & This paper & Lower bound \\
\midrule
Parity-constrained $k$-center & $6$ & \cite{KSA23} & $3$ & $2$ \\
Parity-constrained weighted $k$-center & $7$ & \cite{Li26} & $\mathbf{3}$ & $\mathbf{3}$ \\
Parity-constrained $k$-supplier & $9$ & \cite{XHM25} & $5$ & $3$ \\
Parity-constrained weighted $k$-supplier & $9$ & \cite{Li26} & $5$ & $3$ \\
\bottomrule
\end{tabular}
\caption{Approximation ratios. The upper bounds of this paper hold also when some vertices or facilities are unconstrained. All lower bounds hold unless $\mathrm{P}=\mathrm{NP}$, also when every vertex or facility is even-constrained (\cref{sec:hardness}).}
\label{tab:results}
\end{table}

Our results are summarized in \cref{tab:results}.

\begin{theorem}\label{thm:center}
Parity-constrained weighted $k$-center admits a polynomial-time $3$-approximation algorithm, also when some vertices are unconstrained. Unless $\mathrm{P}=\mathrm{NP}$, no polynomial-time $(3-\eps)$-approximation exists for any $\eps>0$, even when every vertex is even-constrained.
\end{theorem}

In particular, parity-constrained weighted $k$-center is exactly as approximable as weighted $k$-center itself, and the ratio for the unweighted problem of Kim et al.\ improves from $6$ to $3$.

\begin{theorem}\label{thm:supplier}
Parity-constrained weighted $k$-supplier admits a polynomial-time $5$-approximation algorithm, also when some facilities are unconstrained.
\end{theorem}

\subsection{Techniques}

All previous algorithms follow the same scheme. Guess the optimal radius $R$, build the threshold graph of pairs at distance at most $R$, choose centers inside each connected component, and finally repair parity: centers whose cluster has the wrong parity are paired up along a tree, and a vertex is moved from one cluster to the next along each pair. Li's key insight~\cite{Li26} is to choose the centers so that a repair without opening or closing centers is always possible. Each component $G_\ell$ has a set $D_\ell$ of representatives, pairwise more than $2$ hops apart and covering all vertices within $2$ hops. A two-state dynamic program picks one center in the closed neighborhood of each representative, plus possibly one extra odd center, of minimum total weight, subject to the condition that the parities of the chosen centers sum to the size of the component modulo $2$. This condition makes the number of invalid centers even, and a join on a tree spanning the chosen centers then repairs all of them.

The ratio of the repair is set by the length of the tree edges plus the distance from the moved vertex to the far endpoint. Li uses an arbitrary maximal independent set of $G_\ell^2$, whose tree edges may span $5$ hops between representatives and $7$ between the centers, and moves the center itself, giving $7$; in the supplier case the edges span up to $8$ hops between facilities and an anchor client is moved, giving $9$. We change two things.

\begin{enumerate}[label=(\roman*)]
\item \emph{Greedy representatives.} As in the classical algorithms for $k$-center with capacities~\cite{KS00} and in the algorithm of Kim et al.~\cite{KSA23}, we add representatives one at a time, each exactly $3$ hops from an earlier one. The representatives then form a maximal independent set of $G_\ell^2$, as Li's selection needs, and are spanned by a tree whose edges have exactly $3$ hops. In the supplier case the same idea gives client representatives joined by tree edges of exactly $4$ hops.
\item \emph{Short-range units.} For each tree edge from a child representative $c$ to its parent $p$, we fix the vertex $u_c$ next to $c$ on a shortest $c$--$p$ path and assign it to the center $s(c)$ chosen for $c$. When the join uses the edge, $u_c$ moves to $s(p)$, at distance at most $2+1=3$ hops. Distinct edges get distinct units, because two representatives are more than $2$ hops apart. In the supplier case we move the child representative itself, at distance at most $4+1=5$.
\end{enumerate}

The extra odd center of Li's selection is given exactly one vertex to serve and is left out of the tree. Finally, \cref{sec:hardness} shows by a simple duplication argument that parity constraints, even when they are all \textquotedblleft even\textquotedblright, do not make weighted $k$-center easier, so the hardness result of Chuzhoy et al.~\cite{CGHKKKN05} transfers.

\subsection{Related work}

The power-of-graphs technique of Hochbaum and Shmoys~\cite{HS86} underlies almost all algorithms for bottleneck clustering, including all algorithms discussed here. Tree-based repairs, in which a spanning tree of well-separated representatives guides a chain of reassignments, were introduced for capacitated $k$-center by Khuller and Sussmann~\cite{KS00} and refined by Cygan, Hajiaghayi, and Khuller~\cite{CHK12} and by An et al.~\cite{ABCGMS15}; Kim et al.\ adapted the idea to parity~\cite{KSA23}. For parity-constrained facility location, Kim et al.\ gave a $(3\rho+2)$-approximation, where $\rho$ is the ratio for uncapacitated facility location, by computing a $T$-join~\cite{EJ73} on an auxiliary graph. Li~\cite{Li26} also uses $T$-joins, on a tree, as do we. Parity constraints restrict the cluster sizes modulo $2$; other constraints on cluster sizes are capacities~\cite{KS00,CHK12,ABCGMS15} and lower bounds, as in $r$-gather clustering~\cite{AggarwalPFTKKZ10}. Weighted $k$-center is also called knapsack center, and Chen et al.~\cite{ChenLLW16} studied it together with its matroid generalization. We are not aware of other approximation results for parity-constrained clustering.

\subsection{Organization}

\Cref{sec:prelim} fixes notation and collects simple facts on parity and joins. \Cref{sec:reps} constructs the greedy representatives and \cref{sec:selection} presents Li's selection step with complete proofs. \Cref{sec:center} gives the $3$-approximation for weighted $k$-center and \cref{sec:hardness} the matching lower bound. \Cref{sec:supplier} gives the $5$-approximation for weighted $k$-supplier, and \cref{sec:remarks} discusses open problems.

\section{Preliminaries}\label{sec:prelim}

\paragraph{Problems.}
An instance consists of a set $F$ of facilities, a set $C$ of clients, a metric $d$ on $F\cup C$, weights $w_i\ge 0$ for $i\in F$, a budget $k\ge 0$, and for each $i\in F$ a nonempty set $\Par_i\subseteq\{0,1\}$ of \emph{admissible parities}: $\Par_i=\{1\}$ for odd-constrained, $\{0\}$ for even-constrained, and $\{0,1\}$ for unconstrained facilities. A solution is a set $S\subseteq F$ with $w(S)=\sum_{i\in S}w_i\le k$ together with an assignment $\sigma:C\to S$ such that $|\sigma^{-1}(i)|\bmod 2\in\Par_i$ for every $i\in S$. Its radius is $\max_{j\in C}d(j,\sigma(j))$, and $\Opt$ denotes the optimal radius. In \emph{weighted $k$-center} we have $F=C=V$; an open center is then also a vertex that must be assigned, possibly to a different open center, exactly as in~\cite{KSA23,Li26}. In \emph{weighted $k$-supplier}, $F$ and $C$ are disjoint. The unweighted problems are the special case $w\equiv 1$. As usual, distinct points may lie at distance $0$, so $d$ may be a pseudometric; our algorithms use only the triangle inequality.

\paragraph{Threshold graphs.}
The optimal radius lies in the polynomial-size set $\cR=\{d(i,j): i\in F,\ j\in C\}$. For $R\in\cR$, the threshold graph $\Gamma_R$ joins two vertices at distance at most $R$ in the center case, and joins a facility and a client at distance at most $R$ in the supplier case, where it is bipartite. We write $G_1,\dots,G_L$ for the connected components of $\Gamma_R$, and $F_\ell$, $C_\ell$ for the facilities and clients of $G_\ell$. For vertices $x,y$ of a component $G$, $\dG(x,y)$ is the number of edges of a shortest $x$--$y$ path in $G$; by the triangle inequality, $d(x,y)\le R\cdot\dG(x,y)$. In the center case $\Nb[x]=\{y:\dG(x,y)\le 1\}$ is the closed neighborhood of $x$, and in the supplier case $\Nb_R(q)=\{i\in F:d(i,q)\le R\}$ is the facility neighborhood of a client $q$.

\begin{lemma}[Locality~{\cite[Lemma~1]{Li26}}]\label{lem:locality}
If $R\ge\Opt$, every client and its optimal facility lie in the same component of $\Gamma_R$. Hence the optimal facilities in $G_\ell$ serve exactly $C_\ell$.
\end{lemma}

\begin{proof}
A client $j$ and its optimal facility $\sigma^*(j)$ satisfy $d(j,\sigma^*(j))\le\Opt\le R$, so they are equal or adjacent in $\Gamma_R$.
\end{proof}

\paragraph{Target parities and compatibility.}
Inside a component $G_\ell$, our algorithms open a set $S_\ell\subseteq F_\ell$ and fix for every $i\in S_\ell$ a \emph{target parity} $\tau_i\in\Par_i$. For an assignment $\sigma:C_\ell\to S_\ell$, a facility $i\in S_\ell$ is \emph{invalid} if $|\sigma^{-1}(i)|\not\equiv\tau_i\pmod 2$. The pair $(S_\ell,\tau)$ is \emph{compatible} if $\sum_{i\in S_\ell}\tau_i\equiv|C_\ell|\pmod 2$.

\begin{lemma}\label{lem:even}
For every $(S_\ell,\tau)$ and every $\sigma:C_\ell\to S_\ell$, the number of invalid facilities is congruent to $|C_\ell|+\sum_{i\in S_\ell}\tau_i$ modulo $2$. In particular, if $(S_\ell,\tau)$ is compatible, the number of invalid facilities is even.
\end{lemma}

\begin{proof}
A facility $i$ is invalid exactly when $|\sigma^{-1}(i)|+\tau_i$ is odd. Summing $|\sigma^{-1}(i)|+\tau_i$ over $i\in S_\ell$ gives $|C_\ell|+\sum_i\tau_i$, and this sum is congruent modulo $2$ to the number of odd terms.
\end{proof}

\paragraph{Joins on trees.}
For a graph $H$ and a set $U\subseteq V(H)$ of even size, a \emph{$U$-join} is a set $J\subseteq E(H)$ such that $\deg_J(v)$ is odd exactly for $v\in U$~\cite{EJ73}.

\begin{lemma}[{\cite[Lemma~2]{Li26}}]\label{lem:join}
Let $T$ be a tree rooted at $r$ and let $U\subseteq V(T)$ have even size. Let $J$ contain the edge from $v\neq r$ to its parent if and only if the subtree of $T$ rooted at $v$ contains an odd number of vertices of $U$. Then $J$ is a $U$-join, computable in linear time.
\end{lemma}

\begin{proof}
For a vertex $v$, let $T_v$ be the subtree rooted at $v$, and let $\chi(v)=1$ if $|U\cap V(T_v)|$ is odd and $\chi(v)=0$ otherwise. For $v\ne r$ with children $c_1,\dots,c_h$, the edges of $J$ at $v$ are the edge to its parent if $\chi(v)=1$ and the edges to the children $c_g$ with $\chi(c_g)=1$. Write $[v\in U]$ for $1$ if $v\in U$ and $0$ otherwise. Since $|U\cap V(T_v)|=[v\in U]+\sum_g|U\cap V(T_{c_g})|$, we get $\deg_J(v)=\chi(v)+\sum_g\chi(c_g)\equiv[v\in U]\pmod 2$. For the root, $\deg_J(r)=\sum_g\chi(c_g)\equiv|U|-[r\in U]\equiv[r\in U]$, because $|U|$ is even. All values $\chi(v)$ are computed in one bottom-up pass.
\end{proof}

The following observation turns a join into reassignments.

\begin{lemma}\label{lem:moves}
Let $\sigma$ be an assignment, and let $\sigma'$ be obtained from $\sigma$ by moving distinct clients $x_1,\dots,x_m$ with $\sigma(x_t)=a_t$ to $\sigma'(x_t)=b_t\ne a_t$. Then for every facility $i$, $|\sigma'^{-1}(i)|-|\sigma^{-1}(i)|$ is congruent modulo $2$ to the number of indices $t$ with $i\in\{a_t,b_t\}$.
\end{lemma}

\begin{proof}
Each move decreases the load of $a_t$ by one and increases the load of $b_t$ by one, and leaves all other loads unchanged.
\end{proof}

\section{Greedy representatives}\label{sec:reps}

In this section we fix a candidate radius $R$ and a component $G=G_\ell$ of $\Gamma_R$, and we drop the index $\ell$.

\subsection{The center case}

\begin{enumerate}[label=\arabic*.,leftmargin=*]
\item Pick any vertex $r_1$. Set $D:=\{r_1\}$, let $T$ be the tree consisting of the root $r_1$, and set $\rho(v):=r_1$ for every vertex $v$ with $\dG(v,r_1)\le 2$.
\item While some vertex has no representative, pick a vertex $c$ without a representative with $\dG(c,D)=3$, a representative $p\in D$ with $\dG(c,p)=3$, add $c$ to $D$ and to $T$ as a child of $p$, and set $\rho(v):=c$ for every vertex $v$ without a representative and with $\dG(v,c)\le 2$.
\end{enumerate}

\begin{lemma}\label{lem:reps-center}
The procedure is well defined and runs in polynomial time. When it stops:
\begin{enumerate}[label=(\alph*)]
\item distinct representatives $r,r'\in D$ satisfy $\dG(r,r')\ge 3$, so $D$ is an independent set of $G^2$ and the closed neighborhoods $\Nb[r]$, $r\in D$, are pairwise disjoint;
\item every vertex $v$ satisfies $\dG(v,\rho(v))\le 2$, and $\rho(r)=r$ for $r\in D$; in particular $D$ is a maximal independent set of $G^2$;
\item $T$ is a spanning tree of $D$ and every edge $cp$ of $T$ satisfies $\dG(c,p)=3$.
\end{enumerate}
\end{lemma}

\begin{proof}
When a representative is added, every vertex within $2$ hops of it receives a representative. Hence every vertex $v$ without a representative satisfies $\dG(v,D)\ge 3$. Suppose some vertex has no representative, and let $c$ be one that is closest to $D$; it exists because $G$ is connected. Let $x$ be the vertex preceding $c$ on a shortest path from $D$ to $c$. Then $x$ is closer to $D$ than $c$, so it has a representative $r=\rho(x)$, and $\dG(c,r)\le\dG(x,r)+1\le 3$. Hence $\dG(c,D)=3$, and step~2 can proceed with $p=r$ or any other representative at distance $3$. Every added representative had no representative before, so it is at least $3$ hops from all earlier ones, which gives~(a); disjointness of the neighborhoods follows since a common neighbor would give a path of length $2$. Each representative assigns itself when it is added, and the procedure stops only when all vertices have representatives within $2$ hops, which gives~(b). Every new representative becomes a child of a representative at distance exactly $3$, which gives~(c). Each iteration adds a representative, so there are at most $|V(G)|$ iterations, each computable by breadth-first search.
\end{proof}

\subsection{The supplier case}

Here $G$ is bipartite, so client-to-client hop distances are even. Two clients are $2$ hops apart exactly when they share a facility neighbor, that is, when they are adjacent in Li's client projection graph~$H^C$~\cite[Section~4.1]{Li26}. We assume that every client of $G$ has a facility neighbor; otherwise $R<\Opt$ and the radius is rejected. A component without clients needs no open facility, so it is ignored.

\begin{enumerate}[label=\arabic*.,leftmargin=*]
\item Pick any client $q_1$. Set $Q:=\{q_1\}$, let $T$ consist of the root $q_1$, and set $\rho(c):=q_1$ for every client $c$ with $\dG(c,q_1)\le 2$.
\item While some client has no representative, pick a client $c$ without a representative with $\dG(c,Q)=4$, a representative $p\in Q$ with $\dG(c,p)=4$, add $c$ to $Q$ and to $T$ as a child of $p$, and set $\rho(c'):=c$ for every client $c'$ without a representative and with $\dG(c',c)\le 2$.
\end{enumerate}

\begin{lemma}\label{lem:reps-supplier}
The procedure is well defined and runs in polynomial time. When it stops, $Q$ is a maximal independent set of $H^C$, so the facility neighborhoods $\Nb_R(q)$, $q\in Q$, are pairwise disjoint~\cite[Lemma~10]{Li26}; every client $c$ satisfies $\dG(c,\rho(c))\le 2$, with $\rho(q)=q$ for $q\in Q$; and $T$ is a spanning tree of $Q$ whose edges $cp$ satisfy $\dG(c,p)=4$.
\end{lemma}

\begin{proof}
As in \cref{lem:reps-center}. A client $c$ without a representative that is closest to $Q$ has, on a shortest path from $Q$, a client $x$ two hops before it; $x$ has a representative $r$, so $\dG(c,r)\le 4$. Since $c$ has no representative, $\dG(c,Q)\ge 3$, and since the distance is even, $\dG(c,Q)=4$. Distinct representatives are at least $4$ hops apart, so no facility is adjacent to two of them, and the neighborhoods $\Nb_R(q)$, $q\in Q$, are pairwise disjoint.
\end{proof}

\section{Li's parity-aware selection}\label{sec:selection}

This section presents the selection step of Li~\cite[Sections~3.2, 4.2 and~5]{Li26}, which we use without change. We include it with complete proofs to keep the paper self-contained.

Fix a radius $R$ and a component $G=G_\ell$, with facilities $F_\ell$ and clients $C_\ell$; in the center case $F_\ell=C_\ell=V(G)$, and we call facilities centers. Let $Z$ be the set of representatives of $G$, namely $D$ in the center case (\cref{lem:reps-center}) and $Q$ in the supplier case (\cref{lem:reps-supplier}). For $z\in Z$, the \emph{candidate set} $\cN(z)$ is $\Nb[z]$ in the center case and $\Nb_R(z)$ in the supplier case. By \cref{lem:reps-center}(a) and \cref{lem:reps-supplier}, candidate sets of distinct representatives are disjoint. Let $\beta=|C_\ell|\bmod 2$.

\begin{definition}[Selections]\label{def:selection}
A \emph{selection} for $G$ consists of
\begin{itemize}
\item a facility $s(z)\in\cN(z)$ with a target parity $\tau_{s(z)}\in\Par_{s(z)}$ for each $z\in Z$, and
\item possibly one \emph{extra} facility $o\in F_\ell\setminus\{s(z):z\in Z\}$ with $1\in\Par_o$ and target parity $\tau_o=1$; in the supplier case, $o$ comes with an \emph{anchor} client $a_o\in C_\ell\setminus Q$ with $d(a_o,o)\le R$,
\end{itemize}
such that the set $S$ of selected facilities, with targets $\tau$, is compatible: $\sum_{i\in S}\tau_i\equiv\beta\pmod 2$. The weight of the selection is $w(S)$.
\end{definition}

The facilities $s(z)$, $z\in Z$, lie in disjoint candidate sets and are therefore pairwise distinct, so each selected facility has a single target. An unconstrained facility may be selected with either target.

\paragraph{Cheapest candidates.}
For a set $X\subseteq F_\ell$ of forbidden facilities (we use only $X=\emptyset$ and $X=\{o\}$), a representative $z\in Z$ and a parity $b\in\{0,1\}$, let
\[
\gamma^b_X(z)=\min\{w_i:\ i\in\cN(z)\setminus X,\ b\in\Par_i\},
\]
with $\min\emptyset=+\infty$, and if $\gamma^b_X(z)<+\infty$ let $c^b_X(z)$ be a facility attaining the minimum (ties are broken arbitrarily). Thus $c^b_X(z)$ is a cheapest candidate of $z$ outside $X$ that admits the target $b$.

\paragraph{The two-state dynamic program.}
Fix an order $Z=\{z_1,\dots,z_m\}$. For $X\subseteq F_\ell$, let $\Phi_X(0,0)=0$, $\Phi_X(0,1)=+\infty$, and for $t=1,\dots,m$ and $p\in\{0,1\}$,
\[
\Phi_X(t,p)=\min_{b\in\{0,1\}}\bigl(\Phi_X(t-1,p\oplus b)+\gamma^b_X(z_t)\bigr),
\]
where $\oplus$ is addition modulo $2$ and $+\infty$ absorbs every sum. Let $b_X(t,p)$ be a minimizing $b$. To \emph{backtrack} from a finite value $\Phi_X(m,p)$, set $p_m=p$ and, for $t=m,m-1,\dots,1$, set $b_t=b_X(t,p_t)$, $s(z_t)=c^{b_t}_X(z_t)$, $\tau_{s(z_t)}=b_t$ and $p_{t-1}=p_t\oplus b_t$.

A \emph{partial choice} of length $t$ avoiding $X$ is a sequence $(i_1,b_1),\dots,(i_t,b_t)$ with $i_j\in\cN(z_j)\setminus X$ and $b_j\in\Par_{i_j}$ for every $j$. Its \emph{parity} is $b_1\oplus\dots\oplus b_t$ and its \emph{weight} is $\sum_{j}w_{i_j}$.

\begin{lemma}\label{lem:dp}
For every $X\subseteq F_\ell$, $t\in\{0,\dots,m\}$ and $p\in\{0,1\}$, $\Phi_X(t,p)$ is the minimum weight of a partial choice of length $t$ avoiding $X$ with parity $p$, or $+\infty$ if no such choice exists. If $\Phi_X(m,p)<+\infty$, backtracking returns a partial choice $(s(z_1),b_1),\dots,(s(z_m),b_m)$ of length $m$ avoiding $X$, with parity $p$ and weight $\Phi_X(m,p)$.
\end{lemma}

\begin{proof}
We use induction on $t$. For $t=0$, the only partial choice is the empty one, which has parity $0$ and weight $0$. Let $t\ge 1$. A partial choice of length $t$ with parity $p$ consists of a partial choice of length $t-1$ with parity $p\oplus b_t$, followed by a pair $(i_t,b_t)$ with $i_t\in\cN(z_t)\setminus X$ and $b_t\in\Par_{i_t}$, and the two parts can be chosen independently of each other. Hence, for a fixed value $b$ of $b_t$, the minimum weight is the minimum weight of the first part, which is $\Phi_X(t-1,p\oplus b)$ by induction, plus the minimum of $w_{i_t}$ over the admissible $i_t$, which is $\gamma^b_X(z_t)$. Minimizing over $b$ gives the recurrence. The same induction shows that backtracking from $(t,p)$ picks, at step $t$, a value $b_t$ and the facility $c^{b_t}_X(z_t)$ that attain this minimum.
\end{proof}

\paragraph{The selection procedure.}
Call $o\in F_\ell$ an \emph{eligible extra facility} if $1\in\Par_o$ and, in the supplier case, some client $a\in C_\ell\setminus Q$ satisfies $d(a,o)\le R$; in that case fix one such client as $a_o$.
\begin{enumerate}[label=\arabic*.,leftmargin=*]
\item Compute $V_\emptyset=\Phi_\emptyset(m,\beta)$.
\item For every eligible extra facility $o$, compute $V_o=\Phi_{\{o\}}(m,\beta\oplus 1)+w_o$.
\item If all these values are $+\infty$, report that $G$ has no selection. Otherwise take a smallest value. If it is $V_\emptyset$, backtrack from $\Phi_\emptyset(m,\beta)$. If it is $V_o$, backtrack from $\Phi_{\{o\}}(m,\beta\oplus 1)$ and add the extra facility $o$, with $\tau_o=1$ and, in the supplier case, the anchor $a_o$.
\end{enumerate}

\begin{lemma}\label{lem:selection-alg}
The selection procedure runs in polynomial time and returns a minimum-weight selection for $G$, or correctly reports that $G$ has no selection.
\end{lemma}

\begin{proof}
Consider first selections without an extra facility. Each of them gives the partial choice $(s(z_1),\tau_{s(z_1)}),\dots,(s(z_m),\tau_{s(z_m)})$ of length $m$ avoiding $\emptyset$, and compatibility says that this choice has parity $\beta$. Conversely, a partial choice $(i_1,b_1),\dots,(i_m,b_m)$ of length $m$ with parity $\beta$ is a selection with $s(z_j)=i_j$ and $\tau_{i_j}=b_j$: the facilities $i_j$ are pairwise distinct because they lie in disjoint candidate sets, and the parity is exactly the compatibility condition. In both directions the weight of the selection equals the weight of the choice, because the facilities are distinct. By \cref{lem:dp}, the minimum weight of a selection without an extra facility is therefore $V_\emptyset$.

Next consider selections with a given extra facility $o$. Here $o$ must be eligible, and the facilities $s(z)$ must avoid $o$. Since $\tau_o=1$, compatibility says that the targets $\tau_{s(z)}$ sum to $\beta\oplus 1$. As above, such selections correspond to partial choices of length $m$ avoiding $\{o\}$ with parity $\beta\oplus 1$, and the weight of the selection is the weight of the choice plus $w_o$. In the supplier case, the anchor enters neither the weight nor any other condition, so the fixed anchor $a_o$ may be used. By \cref{lem:dp}, the minimum weight of a selection with extra facility $o$ is $V_o$.

Hence the smallest of the values $V_\emptyset$ and $V_o$ is the minimum weight of a selection, $G$ has no selection exactly when all of them are $+\infty$, and backtracking from a smallest finite value returns a selection of that weight by \cref{lem:dp}.

For the running time, the values $\gamma^b_X(z)$ for all $z$ and $b$ take $O(|F_\ell|)$ time for a fixed $X$, because the candidate sets are disjoint, and the dynamic program then takes $O(m)$ time. There are at most $|F_\ell|+1$ sets $X$, and eligibility of every $o$ can be tested in $O(|F_\ell|\cdot|C_\ell|)$ time.
\end{proof}

Li formulates the dynamic program over \emph{canonical} candidates $c^b_X(z)$ and shows separately that every choice can be replaced by a canonical one with the same parities and no larger weight~\cite[Lemmas~3 and~11]{Li26}; \cref{lem:dp} combines both steps. Unconstrained facilities are handled, as in~\cite[Section~5]{Li26}, by the condition $b\in\Par_i$ in the definition of $\gamma^b_X(z)$.

\begin{lemma}[Li~\cite{Li26}]\label{lem:selection}
If $R\ge\Opt$, then every component $G_\ell$ has a selection of weight at most $w(S^*\cap F_\ell)$ for every optimal solution $(S^*,\sigma^*)$. Consequently, the minimum-weight selections $S_1,\dots,S_L$ of the components satisfy $\sum_\ell w(S_\ell)\le k$.
\end{lemma}

\begin{proof}
Fix a component $G=G_\ell$ with representatives $Z$, and let $S^*_\ell=S^*\cap F_\ell$. For every $i\in S^*$, let $\tau^*_i=|\sigma^{*-1}(i)|\bmod 2$; since $(S^*,\sigma^*)$ is feasible, $\tau^*_i\in\Par_i$. By \cref{lem:locality}, a client of $C_\ell$ is served by a facility of $S^*_\ell$, and a facility of $S^*_\ell$ serves only clients of $C_\ell$. Hence the clusters of the facilities in $S^*_\ell$ partition $C_\ell$, and
\begin{equation}\label{eq:opt-parity}
\sum_{i\in S^*_\ell}\tau^*_i\equiv\sum_{i\in S^*_\ell}|\sigma^{*-1}(i)|=|C_\ell|\equiv\beta\pmod 2.
\end{equation}
Every representative $z\in Z$ is a client. The facility $s^*(z)=\sigma^*(z)$ satisfies $d(z,s^*(z))\le\Opt\le R$, so $s^*(z)\in\cN(z)$: in the center case, $s^*(z)$ is $z$ or a neighbor of $z$ in $\Gamma_R$; in the supplier case, this is the definition of $\Nb_R(z)$. The facilities $s^*(z)$, $z\in Z$, are pairwise distinct because the candidate sets are disjoint. Let $A=\{s^*(z):z\in Z\}\subseteq S^*_\ell$.

If $\sum_{z\in Z}\tau^*_{s^*(z)}\equiv\beta$, then $s(z)=s^*(z)$ with targets $\tau^*$ is a selection without an extra facility, of weight $w(A)\le w(S^*_\ell)$, since weights are nonnegative.

Otherwise, \eqref{eq:opt-parity} gives $\sum_{i\in S^*_\ell\setminus A}\tau^*_i\equiv 1$, so some $o\in S^*_\ell\setminus A$ has $\tau^*_o=1$, and in particular $1\in\Par_o$. In the supplier case, $o$ serves an odd, hence positive, number of clients; let $a$ be one of them. Then $d(a,o)\le\Opt\le R$, and $a\notin Q$, since otherwise $o=\sigma^*(a)=s^*(a)\in A$. Hence $o$ is an eligible extra facility in both cases. Now $s(z)=s^*(z)$ with targets $\tau^*$, together with the extra facility $o$, $\tau_o=1$ and the anchor $a$, is a selection: $o\notin A$, and compatibility holds because the targets of $A$ sum to $\beta\oplus 1$. Its weight is $w(A)+w_o\le w(S^*_\ell)$.

In both cases the minimum-weight selection $S_\ell$ satisfies $w(S_\ell)\le w(S^*_\ell)$. The sets $S^*_\ell$, $\ell=1,\dots,L$, are disjoint subsets of $S^*$, so $\sum_\ell w(S_\ell)\le w(S^*)\le k$.
\end{proof}

\Cref{lem:selection} combines Lemmas~4, 5, 12 and~13 and Proposition~19 of~\cite{Li26}. Li states these results for an arbitrary maximal independent set of $G_\ell^2$ (center case) or of the client projection graph $H^C_\ell$ (supplier case). The proofs above use only that candidate sets of distinct representatives are disjoint; maximality is used in~\cite{Li26} only for the initial assignment and the support tree (the connectivity of the representative graph and the attachment of the extra center), both of which we construct ourselves. The algorithm rejects $R$ if some component has no selection or if $\sum_\ell w(S_\ell)>k$; by \cref{lem:selection}, this happens only if $R<\Opt$.

\section{A 3-approximation for parity-constrained weighted \texorpdfstring{$k$}{k}-center}\label{sec:center}

Fix an accepted radius $R$ and a component $G$ with greedy representatives $D$, tree $T$, map $\rho$ (\cref{lem:reps-center}), and a minimum-weight selection $(S,\tau)$ with centers $s(r)$, $r\in D$, and possibly an extra center $o$ (\cref{def:selection}).

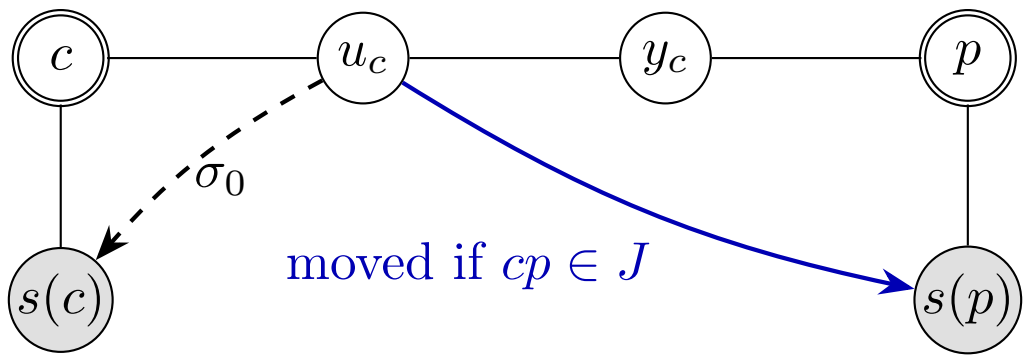
\begin{figure}[t]
\centering
\begin{tikzpicture}[
  vtx/.style={circle,draw,minimum size=6mm,inner sep=0pt,font=\small},
  rep/.style={vtx,double},
  ctr/.style={vtx,fill=black!12},
  >=Stealth]
\node[rep] (c) at (0,0) {$c$};
\node[vtx] (u) at (2,0) {$u_c$};
\node[vtx] (y) at (4,0) {$y_c$};
\node[rep] (p) at (6,0) {$p$};
\node[ctr] (sc) at (0,-1.6) {$s(c)$};
\node[ctr] (sp) at (6,-1.6) {$s(p)$};
\draw (c)--(u)--(y)--(p);
\draw (c)--(sc);
\draw (p)--(sp);
\draw[->,dashed,thick] (u) to[bend right=10] node[below,font=\small,pos=0.4]{$\sigma_0$} (sc);
\draw[->,thick,blue!70!black] (u) to[bend right=10] node[below left,font=\small,pos=0.55]{moved if $cp\in J$} (sp);
\end{tikzpicture}
\caption{A tree edge $cp$ of $T$ with its unit $u_c$. Representatives are double circles and selected centers are shaded. Initially $u_c$ is assigned to $s(c)$, at most $2$ hops away. If the join uses the edge $cp$, then $u_c$ moves to $s(p)$, at most $2+1=3$ hops away. Some of the drawn vertices may coincide; for instance $s(c)$ may equal $c$ or $u_c$.}
\label{fig:unit}
\end{figure}

\paragraph{Units.}
For every non-root representative $c$ with parent $p$ in $T$, fix a shortest path $c,u_c,y_c,p$ in $G$; it has $3$ edges by \cref{lem:reps-center}(c). We call $u_c$ the \emph{unit} of $c$. Thus $\dG(u_c,c)=1$ and $\dG(u_c,p)=2$. See \cref{fig:unit}.

\begin{lemma}\label{lem:units}
\begin{enumerate}[label=(\alph*)]
\item Distinct non-root representatives have distinct units.
\item No unit is a representative.
\item If a unit $u_c$ is a selected center, then $u_c=s(c)$ or $u_c=o$.
\end{enumerate}
\end{lemma}

\begin{proof}
(a)~If $u_c=u_{c'}$ for $c\ne c'$, then $\dG(c,c')\le 2$, contradicting \cref{lem:reps-center}(a). (b)~A unit is adjacent to a representative, while representatives are pairwise at least $3$ hops apart. (c)~If $u_c=s(r)$, then $u_c\in\Nb[r]\cap\Nb[c]$, and the neighborhoods of distinct representatives are disjoint, so $r=c$.
\end{proof}

\paragraph{Initial assignment.}
Define $\sigma_0:V(G)\to S$ as follows.
\begin{enumerate}[label=(A\arabic*),leftmargin=*]
\item\label{it:unit} Every unit $u_c$ is assigned to $\sigma_0(u_c):=s(c)$.
\item\label{it:extra} If an extra center $o$ was selected: if $o$ is not a unit, set $\sigma_0(o):=o$; if $o=u_c$ is a unit, it is already assigned by~\ref{it:unit}, and we set $\sigma_0(c):=o$ instead.
\item\label{it:rest} Every other vertex $v$ is assigned to $\sigma_0(v):=s(\rho(v))$.
\end{enumerate}
By \cref{lem:units}(a) and~(b), rules~\ref{it:unit} and~\ref{it:extra} never assign the same vertex twice, so $\sigma_0$ is well defined. Note that rule~\ref{it:rest} also covers the selected centers other than $o$ that are not units: they are assigned to the center of their representative, which may be another center. As in~\cite{KSA23,Li26}, nothing requires a center to serve itself.

\begin{lemma}\label{lem:sigma0}
Every vertex $v$ satisfies $\dG(v,\sigma_0(v))\le 3$. If an extra center $o$ was selected, exactly one vertex is assigned to $o$, so $o$ is valid. Every unit $u_c$ is assigned to $s(c)$.
\end{lemma}

\begin{proof}
For a unit, $\dG(u_c,s(c))\le\dG(u_c,c)+\dG(c,s(c))\le 1+1=2$. In rule~\ref{it:extra}, $\dG(o,o)=0$; in its second case $o=u_c$, so $\dG(c,o)=\dG(c,u_c)=1$. In rule~\ref{it:rest}, $\dG(v,s(\rho(v)))\le 2+1=3$ by \cref{lem:reps-center}(b). Rules~\ref{it:unit} and~\ref{it:rest} assign vertices only to centers of the form $s(r)$, and $o$ is not of this form; rule~\ref{it:extra} assigns exactly one vertex to $o$. Since $\tau_o=1$, $o$ is valid. The last statement is rule~\ref{it:unit}.
\end{proof}

\paragraph{Repair.}
Let $U\subseteq S$ be the set of centers that are invalid under $\sigma_0$. Since $(S,\tau)$ is compatible, $|U|$ is even by \cref{lem:even}, and $o\notin U$ by \cref{lem:sigma0}. Let $U_D=\{r\in D: s(r)\in U\}$; since $r\mapsto s(r)$ is injective, $|U_D|=|U|$ is even. Let $J$ be the $U_D$-join of \cref{lem:join} in $T$, rooted at the root of $T$. For every edge of $J$ from a child $c$ to its parent $p$, move the unit $u_c$ from $s(c)$ to $s(p)$. Call the resulting assignment $\sigma$.

\begin{lemma}\label{lem:repair-center}
The assignment $\sigma$ is well defined, every center of $S$ is valid under $\sigma$, and every vertex $v$ satisfies $\dG(v,\sigma(v))\le 3$.
\end{lemma}

\begin{proof}
Each non-root representative $c$ has exactly one parent edge, so each unit is moved at most once. By \cref{lem:units}(a), distinct edges move distinct units. By \cref{lem:sigma0}, the unit $u_c$ is assigned to $s(c)$ when it is moved, and $s(c)\ne s(p)$, so every move is a genuine move from $s(c)$ to $s(p)$.

\emph{Parity.} By \cref{lem:moves}, the load of $s(r)$ changes parity exactly $\deg_J(r)$ times modulo $2$, which is odd if and only if $r\in U_D$, that is, $s(r)\in U$. Hence all centers $s(r)$ are valid under $\sigma$. The extra center $o$ is never an endpoint of a move, so its load is still $1$; if $o=u_c$ is moved, it is the vertex $o$ that moves, as a client, while $c$ stays assigned to $o$.

\emph{Distance.} A moved unit satisfies $\dG(u_c,s(p))\le\dG(u_c,p)+\dG(p,s(p))\le 2+1=3$. All other vertices keep their assignment under $\sigma_0$, which is within $3$ hops by \cref{lem:sigma0}.
\end{proof}

If $D$ has a single representative, then $T$ has no edges, so $U_D$ is an even subset of a singleton and hence empty, and $\sigma=\sigma_0$ is already feasible.

\begin{algorithm}[t]
\caption{Parity-constrained weighted $k$-center. The supplier version replaces $D$ by $Q$, uses the initial assignment of \cref{sec:supplier}, and moves the child representative $c$ instead of the unit $u_c$.}
\label{alg:center}
\begin{algorithmic}[1]
\For{$R\in\cR$ in increasing order}
  \State compute the components $G_1,\dots,G_L$ of $\Gamma_R$
  \State in each $G_\ell$, compute greedy representatives $D_\ell$, a tree $T_\ell$ and a map $\rho$ \Comment{\cref{lem:reps-center}}
  \State in each $G_\ell$, compute a minimum-weight selection $(S_\ell,\tau)$ \Comment{\cref{lem:selection-alg}}
  \If{every component has a selection and $\sum_\ell w(S_\ell)\le k$}
    \State $\hat R\gets R$; \textbf{break}
  \EndIf
\EndFor
\If{no radius was accepted} \Return \textsc{infeasible} \EndIf
\For{each component $G_\ell$ of $\Gamma_{\hat R}$}
  \State fix the units $u_c$ of the non-root representatives of $T_\ell$
  \State build the initial assignment $\sigma_0$ by rules \ref{it:unit}--\ref{it:rest}
  \State $U_D\gets\{r\in D_\ell:\ s(r)\text{ is invalid under }\sigma_0\}$, and let $J$ be the $U_D$-join of \cref{lem:join} in $T_\ell$
  \State $\sigma\gets\sigma_0$; for every edge of $J$ from a child $c$ to its parent $p$, set $\sigma(u_c)\gets s(p)$
\EndFor
\State \Return $S=\bigcup_\ell S_\ell$ and $\sigma$
\end{algorithmic}
\end{algorithm}

\begin{remark}\label{rem:model}
As in~\cite{KSA23,Li26}, an open center is a vertex like any other and may be assigned to a different open center. The algorithm uses this in two places: rule~\ref{it:rest} may assign a selected center to the center of another representative, and the repair may move a unit that is itself a selected center. We do not know whether the ratio $3$ is achievable in the variant in which every open center must be assigned to itself.
\end{remark}

\begin{proof}[Proof of the algorithmic part of \cref{thm:center}]
The algorithm is summarized in \cref{alg:center}. Try the candidate radii $R\in\cR$ in increasing order. For each $R$, compute greedy representatives in each component (\cref{lem:reps-center}) and a minimum-weight selection (\cref{lem:selection-alg}), and reject $R$ if a selection is missing or the total weight exceeds $k$. If every radius is rejected, the instance has no solution, since otherwise $\Opt\in\cR$ would not be rejected by \cref{lem:selection}. Otherwise, let $\hat R$ be the first radius that is not rejected; by \cref{lem:selection}, $\hat R\le\Opt$. For $\hat R$, compute $\sigma$ in every component as above. The union of the selected centers has weight at most $k$, every open center is valid by \cref{lem:repair-center}, and every vertex $v$ satisfies $d(v,\sigma(v))\le\hat R\cdot\dG(v,\sigma(v))\le 3\hat R\le 3\Opt$. All steps take polynomial time. Unconstrained vertices are covered because the repair uses only the target parities $\tau$ chosen by the selection.
\end{proof}

\section{Hardness}\label{sec:hardness}

When unconstrained vertices are allowed, weighted $k$-center is the special case in which every vertex is unconstrained, so its lower bound applies directly. We show that it persists when every vertex has a parity constraint, as in the models of Xia, Han, and Mei~\cite{XHM25,XHM27}, and even when every constraint is \textquotedblleft even\textquotedblright.

\begin{lemma}\label{lem:dup}
There is a polynomial-time reduction that maps every weighted $k$-center instance $(V,d,w,k)$ with $w(V)>k$ to a parity-constrained weighted $k$-center instance with the same budget and the same optimal radius, in which every vertex is even-constrained. Moreover, any solution of the new instance can be turned in polynomial time into a solution of the original instance of no larger radius.
\end{lemma}

\begin{proof}
Let $\delta=\min\{d(u,v):u\ne v\}$; if $|V|=1$, neither instance has a solution. Replace every vertex $v$ by two copies $v^1,v^2$ of weight $w_v$, both even-constrained, and define $d'(u^a,v^b)=d(u,v)$ for $u\ne v$ and $d'(v^1,v^2)=\delta$. Then $d'$ satisfies the triangle inequality: a triangle with three distinct underlying points is a triangle of $d$; a triangle $u^a,u^b,v^c$ satisfies $d(u,v)\le\delta+d(u,v)$ and $\delta\le 2d(u,v)$.

Let $(S,\sigma)$ be a solution of the original instance of radius $R$. Since $w(V)>k$, some vertex $v$ is not opened, so $R\ge d(v,\sigma(v))\ge\delta$. Open $\{s^1:s\in S\}$ and assign both copies of every $u$ to $\sigma(u)^1$. The weight is unchanged, the cluster of $s^1$ consists of both copies of each vertex of $\sigma^{-1}(s)$ and so has even size, and every copy is within distance $\max(R,\delta)=R$ of its center.

Conversely, let $(S',\sigma')$ be a solution of the new instance of radius $R'$. Let $S=\{v:v^1\in S'\text{ or }v^2\in S'\}$, so $w(S)\le w(S')\le k$, and assign every $u\in V$ to the underlying point $s$ of $\sigma'(u^1)$. If $s\ne u$, then $d(u,s)=d'(u^1,\sigma'(u^1))\le R'$, and otherwise the distance is $0$. Hence $(S,\sigma)$ has radius at most $R'$.
\end{proof}

\begin{proof}[Proof of the hardness part of \cref{thm:center}]
Chuzhoy et al.~\cite[Theorem~4.1]{CGHKKKN05} proved that it is NP-hard to approximate weighted $k$-center (\textquotedblleft metric $k$-center with costs\textquotedblright) within a factor less than $3$. Instances with $w(V)\le k$ are solved optimally by opening every vertex. For the others, a $(3-\eps)$-approximation for parity-constrained weighted $k$-center with all vertices even-constrained, applied to the instance of \cref{lem:dup} and followed by the conversion back, would give a $(3-\eps)$-approximation for weighted $k$-center.
\end{proof}

\begin{proposition}\label{prop:other-lb}
Unless $\mathrm{P}=\mathrm{NP}$, for every $\eps>0$,
\begin{enumerate}[label=(\alph*)]
\item there is no polynomial-time $(2-\eps)$-approximation for parity-constrained $k$-center, even when every vertex is even-constrained, and
\item there is no polynomial-time $(3-\eps)$-approximation for parity-constrained $k$-supplier, and hence for parity-constrained weighted $k$-supplier, even when every facility is even-constrained.
\end{enumerate}
\end{proposition}

\begin{proof}
(a)~Apply \cref{lem:dup} with $w\equiv 1$; the new instance is again unweighted, and instances with $|V|\le k$ are solved optimally by opening every vertex. The result then follows from the hardness of $k$-center~\cite{HN79}.

(b)~Replace every client $j$ by two copies at the location of $j$, so at distance $0$ from each other and at distance $d(j,x)$ from every other point $x$, and make every facility even-constrained. Assigning both copies of $j$ to the facility that serves $j$ turns a solution of the original instance into one of the same radius in which every load is doubled, hence even. Conversely, assigning $j$ to the facility that serves its first copy turns a solution of the new instance into one of no larger radius. The result now follows from the hardness of $k$-supplier~\cite{HS86}.
\end{proof}

\section{A 5-approximation for parity-constrained weighted \texorpdfstring{$k$}{k}-supplier}\label{sec:supplier}

Fix an accepted radius $R$ and a component $G=G_\ell$ with greedy client representatives $Q$, tree $T$, map $\rho$ (\cref{lem:reps-supplier}), and a minimum-weight selection $(S,\tau)$ with facilities $s(q)$, $q\in Q$, and possibly an extra facility $o$ with anchor $a_o\in C_\ell\setminus Q$ (\cref{def:selection}).

\paragraph{Initial assignment.}
If an extra facility $o$ was selected, set $\sigma_0(a_o):=o$. Every other client $c$ is assigned to $\sigma_0(c):=s(\rho(c))$.

\begin{lemma}\label{lem:sigma0-supplier}
Every client $c$ satisfies $\dG(c,\sigma_0(c))\le 3$. If an extra facility $o$ was selected, it serves exactly the client $a_o$, so it is valid. Every representative $q\in Q$ is assigned to $s(q)$.
\end{lemma}

\begin{proof}
We have $\dG(a_o,o)=1$ and $\dG(c,s(\rho(c)))\le 2+1=3$. No client other than $a_o$ is assigned to $o$, because $o\notin\{s(q)\}$, and $\tau_o=1$. Finally $\rho(q)=q$ and $a_o\notin Q$.
\end{proof}

\paragraph{Repair.}
Let $U$ be the set of facilities that are invalid under $\sigma_0$; by \cref{lem:even}, $|U|$ is even, and $o\notin U$. Let $U_Q=\{q\in Q:s(q)\in U\}$ and let $J$ be the $U_Q$-join of \cref{lem:join} in $T$, rooted at the root of $T$. For every edge of $J$ from a child $c$ to its parent $p$, move the client $c$ from $s(c)$ to $s(p)$. Call the result $\sigma$.

\begin{lemma}\label{lem:repair-supplier}
The assignment $\sigma$ is well defined, every facility of $S$ is valid under $\sigma$, and every client $c$ satisfies $\dG(c,\sigma(c))\le 5$.
\end{lemma}

\begin{proof}
Each representative is the child of at most one edge, so it moves at most once, and before moving it is assigned to its own facility by \cref{lem:sigma0-supplier}. The parity argument is the one of \cref{lem:repair-center}, and $o$ keeps exactly the client $a_o$. A moved representative satisfies $\dG(c,s(p))\le\dG(c,p)+\dG(p,s(p))\le 4+1=5$, and every other client stays within $3$ hops.
\end{proof}

\begin{proof}[Proof of \cref{thm:supplier}]
As for \cref{thm:center}, with \cref{lem:reps-supplier,lem:repair-supplier} in place of \cref{lem:reps-center,lem:repair-center}; the radius is at most $5\hat R\le 5\Opt$.
\end{proof}

In the language of Li, the representative $q$ is the anchor of $s(q)$. The saving comes from moving $q$ along a $4$-hop edge between representatives, rather than along an edge of up to $8$ hops between facilities.

\section{Concluding remarks}\label{sec:remarks}

\Cref{thm:center} settles the approximability of parity-constrained weighted $k$-center at $3$. Two gaps remain.

\paragraph{Parity-constrained $k$-supplier.}
The natural analogue of the unit $u_c$ is a client $x$ that is $2$ hops from both endpoints of a $4$-hop tree edge $cp$. Moving $x$ from $s(c)$ to $s(p)$ would cost at most $3$ hops. However, such clients need not be distinct: several children $c_1,\dots,c_m$ of the same parent $p$ can each reach a single client $x$ through their own facility, while staying $4$ hops apart from one another, so that $x$ is the only client at $2$ hops from both $p$ and each $c_i$. Then at most one of these edges can use a cheap unit. Whether a ratio below $5$ is possible remains open.

\paragraph{Unweighted parity-constrained $k$-center.}
Our ratio $3$ improves the $6$ of Kim et al., but the lower bound is $2$. The framework used here picks each center in the closed neighborhood of a representative and therefore pays $2+1$ hops already in the initial assignment, so a ratio below $3$ would need a different way of choosing centers, as in the $2$-approximations for $k$-center~\cite{Gon85,HS85}. It would be interesting to know whether parity-constrained $k$-center admits a $2$-approximation, as $k$-center does.

\bibliographystyle{plainnat}
\bibliography{refs}

\end{document}